# Depth-resolved characterization of charge-cloud transport in a CdTe-Timepix3 detector for Compton imaging and gamma-ray polarimetry

D.S. Rodrigues[1,3], J.M. Maia[1,2,a], A.M.F. Trindade[1,3], R.M. Curado da Silva[1,3], P.G.H. Carmo[1,3], M. Letra[1], J.F. Sousa[1,4]

[1] *LIP–Laboratory of Instrumentation and Experimental Particle Physics, Rua Larga, 3004-516 Coimbra, Portugal*
[2] *Department of Physics, University of Beira Interior (UBI), Rua Marquês d’Ávila e Bolama, 6201-001 Covilhã, Portugal*
[3] *Department of Physics, University of Coimbra, Rua Larga, 3004-516 Coimbra, Portugal*
[4] *Université Paris-Saclay, CEA, AIM, Gif-sur-Yvette, 91191, France*

[a] Corresponding author. Department of Physics, University of Beira Interior (UBI), Rua Marquês d’Ávila e Bolama, 6201-001 Covilhã, Portugal.
E-mail address: jmaia@ubi.pt (J. M. Maia).

## Abstract

Charge sharing in pixelated semiconductor detectors affects the reconstruction of gamma-ray interactions in Compton imaging and polarimetry. The initial ionization track and subsequent cloud expansion determine how deposited charge spreads across neighboring pixels. Herein, we investigate charge transport in a 2.0 mm-thick CdTe-Timepix3 detector laterally irradiated with linearly polarized, monochromatic synchrotron gamma-ray microbeams at 200 and 300 keV. Centroid-aligned charge projections and integrated Gaussian fits yield effective transverse cloud widths along the *X*- and *Y*-axes versus interaction depth. Independent drift-velocity measurements from muon tracks provide electron mobility and, using the Einstein relation, the thermal-diffusion contribution. A uniformly charged ellipsoid model, fitted to these widths, estimates the initial cloud size and Coulomb-expansion coefficients per drift distance and per drift time.

Extending the depth dependence to a 2.0 mm drift yields maximum effective transverse widths of ~ 42 and ~ 46 μm at 200 and 300 keV, respectively. The corresponding maximum effective charge-cloud radii in the readout plane are ~ 177 and ~ 195 μm. The inferred initial semi-axes along the detector's *X*-, *Y*-, and *Z*-axes are ≈ (55, 55, 53) and ≈ (62, 62, 56) μm, respectively. At 200 and 300 keV, the Coulomb-expansion coefficients are $\approx 0.777 \pm 0.027$ and $\approx 0.827 \pm 0.025$ $mm^{-1}$ per drift distance, corresponding to $\approx (1.22 \pm 0.04) \times 10^{-2}$ and $\approx (1.30 \pm 0.04) \times 10^{-2}$ $ns^{-1}$ per drift time, respectively. These experimentally constrained parameters support detector-response simulations and future event-selection studies in sub-MeV gamma-ray astrophysics, including applications to the THOR-SR Compton telescope.

**Keywords**: Gamma-ray detectors, Cadmium-Telluride (CdTe), Timepix3 ASIC, Charge transport, Coulomb-expansion coefficient, Initial electron-track cloud.

# 1. Introduction

High-granularity CdTe detectors are key to the next generation of astrophysical gamma-ray instruments, enabling high-resolution spectroscopy, Compton imaging, and fine polarimetry in the sub-MeV band [1–6]. The THOR-SR technology (an all-sky Compton telescope for ESA's Space Rider) uses 2.0 mm-thick CdTe-Timepix3 modules to achieve high Compton efficiency, good spatial resolution, and a robust polarimetric response. Recent work with this technology has demonstrated high-precision Compton polarimetry in the 100–300 keV range [6], using accurate measurements of charge clusters read out at the pixelated anode electrode to determine the event type in the Compton interaction sequence and enable event selection.

The CdTe-Timepix3 detector features a 256×256-pixel matrix with a 55 µm pitch and Pt ohmic contacts (pixelated readout anode and common cathode). It provides per-pixel time-of-arrival (ToA) with up to 1.56 ns time resolution, as well as energy (charge) readout, both simultaneously via the Timepix3 ASIC architecture [3]. In finely pixelated detectors, the initial charge-cloud geometry generated by the energetic electron track and subsequent charge transport determine how deposited energy is distributed across neighboring pixels, beyond pixel response. This distribution affects cluster association, reconstructed interaction positions, and ultimately event selection in Compton imaging and polarimetry.

Charge transport models (both analytical and numerical) in semiconductor detectors cover thermal diffusion and Coulomb charge repulsion [7–11]. Applying them to a particular detector requires experimental constraints on the initial cloud shape and expansion parameters. To date there has been very little experimental validation of these models in CdTe/CZT detectors, particularly as a function of interaction depth. To our knowledge, the only experimental data in the literature are on the evolution of the charge cloud in a 5.0 mm-thick CZT-Timepix3 detector as a function of depth for a 120 GeV/c pion track [12].

The resulting parameters are intended to support future modeling of CdTe-Timepix3 detector responses with the MEGAlib simulation toolkit [13]. This will, in turn, enable more accurate modeling of Compton imaging and polarimetry in the 0.1–1 MeV band [5,6] and will inform event selection criteria based on deposited energy and drift distance (interaction depth). More generally, the parameters characterized in this work will guide event reconstruction decisions on whether two closely spaced signals represent a single deposition or two separate interactions. These decisions will affect Compton imaging and/or polarimetry. A few potential uses are summarized below:

- grouping pixels into clusters – the expected cloud size, based on the deposited energy and drift distance, can be used to test whether a distribution is consistent with a single deposition, which in turn helps to prevent the splitting of one cloud or the merging of separate interactions;
- accepting two nearby clusters as a Compton event – by setting minimum separation criteria based on energy and depth and assessing charge-sharing contamination; the choice of cluster separation is of considerable importance to the polarimetric analysis of CdTe-Timepix3-based systems as shown in [6];
- estimating the position and energy of each interaction – a model of the charge distribution across the pixels can be used to assign charge to each site and assess the deviation from the reconstructed position;
- choosing the sequence of interactions and rejecting incompatible sequences – better estimates of energies, positions and their respective uncertainties can be used in Compton kinematic tests and sequence probabilities (*e.g.*, MEGAlib [13] has algorithms for this type of classification); we have already developed a methodology for the polarimetry work [6], but further development is clearly required for the THOR-SR mission to improve the Compton efficiency given the very limited 2-month observation time;

- selecting or assigning weights to events based on azimuthal-angle quality – for a given positional uncertainty, a smaller projected separation between the interactions yields a larger azimuthal uncertainty; the model can help select appropriate cutoffs or weights to balance Compton efficiency against the modulation factor.

In this framework, we focus mainly on the separation between nearby depositions and the azimuthal response following selection [6], as these are the parameters we care about most. The observable is the effective transverse width of the charge profile at the anode (including cloud expansion and pixel response). This makes the connection to event selection much more direct, as it provides an experimental spatial scale for judging whether nearby depositions are consistent with a single deposition.

In this work, we present depth-resolved measurements of effective charge-cloud evolution in a 2.0 mm-thick CdTe-Timepix3 detector using micro-sized, nearly 100% linearly polarized, monochromatic synchrotron gamma-ray beams at 200 keV and 300 keV. First, we present the effective transverse electron-cloud widths along the detector's *X*- and *Y*-axes as a function of interaction depth (*i.e*., drift distance along the *Z*-axis) derived from centroid-aligned charge projections and integrated Gaussian fits. We then use independent measurements of electron drift velocity from throughgoing muon tracks (from natural background) to calculate the electron mobility and, via the Einstein relation, the electron transverse diffusion coefficient. Finally, we apply a general analytical model from [7] to the data to deconvolve the intrinsic contributions to charge-cloud broadening—initial charge-cloud extension, thermal diffusion, and Coulomb repulsion—and, for the first time, use it to estimate the initial charge-cloud dimensions of the photoelectron track, the Coulomb expansion coefficients, and the relative weights of the repulsion and diffusion contributions to the first-order growth coefficients along the *X*- and *Y*-axes.

Finally, we highlight the distinction among the following three important quantities:

- observed effective transverse widths – characterize the measured charge distribution and can underpin cluster grouping and separation criteria;
- intrinsic charge-cloud dimensions – inferred by the model (considering the detector pixel response, which is only important for the initial cloud semi-axes);
- uncertainty of the reconstructed positions – depends on the position estimator, measured charges, thresholds, and noise.

# 2. Experimental setup and methodology

## 2.1. Detector and irradiation setup

In this study, we used a 2.0 mm-thick CdTe-Timepix3 detector with a sensitive area of 1.98 $cm^2$ (14.080 mm × 14.080 mm) provided by ADVACAM [14], as in [6]. It is part of the designated Quad model, composed of four detectors, each connected to the same readout board via two 20-pin flexible flat cables (see Fig. 1). The ADVACAM PIXet Pro data acquisition software allows us to control the detector operating mode and acquisition time, monitor housekeeping sensors such as chip temperature, bias voltage, and leakage current, and view a live image of the active pixels. The Timepix3 ASIC operates in continuous, data-driven mode without a trigger signal and with sparse readout, providing the most information about each interaction (time, energy, position) and achieving a throughput of up to 40 Mhits $s^{-1}$ $cm^{-2}$ [3]. The detector was operated at a bias voltage of –300 V, an energy threshold of 4.0 keV, and a temperature of ≈ 28 ºC.

We performed the measurements at the ESRF ID15A beamline [15,16], which delivers highly linearly polarized (> 99 %) monochromatic photon beams with controlled beam size, flux, and energy bandpass. A detailed description of the beamline mechanical platform is available in [6,15]. For depth-resolved measurements, we fixed the Quad metal baseplate to the computer-controlled mechanical platform, allowing us to adjust the position of the selected CdTe-Timepix3 detector relative to the incident gamma-ray beams. The beams were at 200 keV and 300 keV and were collimated to a square size of 10 μm × 10 μm, so that the irradiation was along the detector *Y*-axis (*i.e*., normal to the *XZ* lateral plane of the detector, see Fig. 1). We also carried out measurements in two different irradiation geometries to look for any measurable effect of the gamma-ray beam polarization on the effective electron-cloud width measured at the pixelated electrode: the vertical configuration (beam polarization along the *Z*-axis) and the horizontal configuration (beam polarization along the *X*-axis).

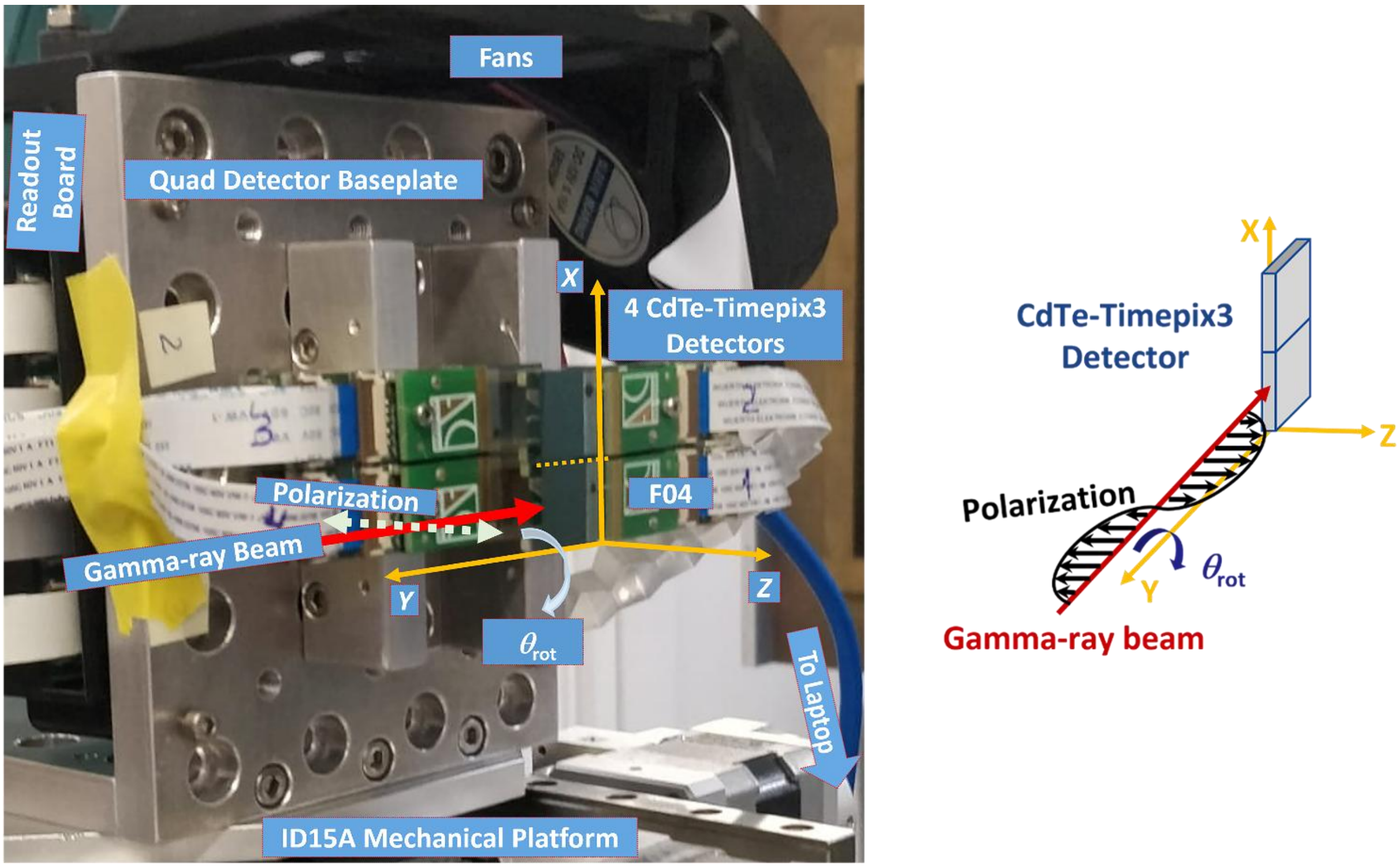

Fig. 1. (Left) Close-up of the CdTe-Timepix3 detector mounted in the ID15A beamline irradiation set-up. The assembly comprises four individual CdTe-Timepix3 detectors in a stack configuration (two on top and two on the bottom). The figure shows the vertical configuration (at $\theta_{rot}$ = 0º). The horizontal configuration is obtained by rotating the Quad detector baseplate around the *Y*-axis by $\theta_{rot}$ = 90º. Gamma-ray irradiation is along the detector *Y*-axis, with the polarization direction collinear with the detector *Z*-axis (vertical configuration) or with the *X*-axis (horizontal configuration). (Right) A simple schematic of the irradiation set-up.

Using cumulative 2D *XY* energy deposition maps, we positioned the detector so the beam grazed the CdTe-Pt cathode interface (z ≅ 2.00 mm), maximizing the beam-trace length and aligning the beam trace with the *Y*-axis. Even with this fine alignment, a measurable residual beam inclination of 2.25° and 0.45° relative to the *Y*-axis in the *XY* plane remained for the horizontal and vertical configurations, respectively (see Fig. 2 below). We also estimated a beam misalignment of less than 0.5° relative to the Z-axis normal in the *YZ* plane.

For the depth-resolved scans, we set the gamma-ray beam flux to $\approx 5 \times 10^3$ hits $s^{-1}$ $pixel^{-1}$. Then we translated the detector along the *Z*-axis in steps of 100 µm or 200 µm, allowing us to probe the evolution of the charge-cloud size inside a 2.0 mm-thick CdTe-Timepix3 detector as a function of depth, *z,* within a 0.3–1.7 mm range, to minimize detector edge effects.

At each depth *z*, we acquired 1.0 min of data in 5.0 s intervals with sufficient gamma-ray event statistics to select single-site events and reconstruct cumulative 2D per-pixel *XY* energy deposition maps recorded by the detector (*i.e*., the charge distribution collected in the pixelated anode). In Fig. 2, we show a few examples of raw data maps with cumulative single-site events selected within a 120 ns coincidence window (this accounts for an estimated maximum electron drift time for the 2.0 mm-thick CdTe-Timepix3 detector). We then applied the event selection procedure described in the following sections to obtain the final event samples. We carried out all data processing, analysis, and visualization using custom Python scripts developed in Microsoft Visual Studio.

## 2.2. Electron cloud size measurement

### 2.2.1. Event selection criteria

After a gamma-ray interaction (200 keV or 300 keV) in the CdTe semiconductor via photoelectric absorption or Compton scattering, each resulting energetic electron (photoelectron or Compton recoil electron) produces an ionization track (CSDA range up to 220 µm [17] for 300 keV). The trail of electron-hole pairs along the track constitutes the initial charge cloud [7,8], and the electrons and holes then drift in opposite directions under the detector's external electric field. During drift, diffusion and electrostatic repulsion affect the charge clouds, which are ultimately collected at the detector electrodes and shared among several pixels. In the CdTe-Timepix3 detector, the small ratio of pixel size to CdTe thickness means the induced signal primarily arises from the region very close to the pixel electrodes (*i.e*., within a drift distance of $z < 200$ µm [4]). For interactions at depths $z > 200$ µm, the charge cloud shared among several pixels therefore arises solely from the final electron cloud collected at the pixel readout electrode.

The working principle of the CdTe-Timepix3 detector is described in [3,4,6]. For each hit, a charge-sensitive preamplifier converts the electron-induced current pulse into a voltage pulse with a constant rise time, which is then compared to a global threshold level (set to 4.0 keV, as previously mentioned). For each hit, the Timepix3 chip's digital front-end provides the time-of-arrival (ToA, with a time granularity of 1.56 ns) and the deposited energy. Together, the ToA and deposited energy, along with the 55 µm pixel pitch, enable fine track reconstruction of the energetic electron via the triggered pixel cluster (as described below).

Typically, a gamma-ray interaction in CdTe produces multiple pixel clusters: one cluster for photoelectric absorption (photoelectron track), two clusters for Compton scattering (Compton recoil electron track and scattered gamma-ray photoelectron track), three clusters for double Compton scattering, etc. In this work, we investigate only one-cluster (single-site) photoelectric absorption events. Photoelectric absorption in CdTe can produce *K*-fluorescence X-rays (energy within 23–31 keV) from Cd and Te atoms (fluorescence yield $\approx 85\%$ [18]). Given their very short mean free path ($< 120$ µm [19]), most fluorescence X-rays generate a secondary charge cloud that can overlap the initial cloud produced by the primary photoelectron in most photoelectric absorption gamma-ray events.

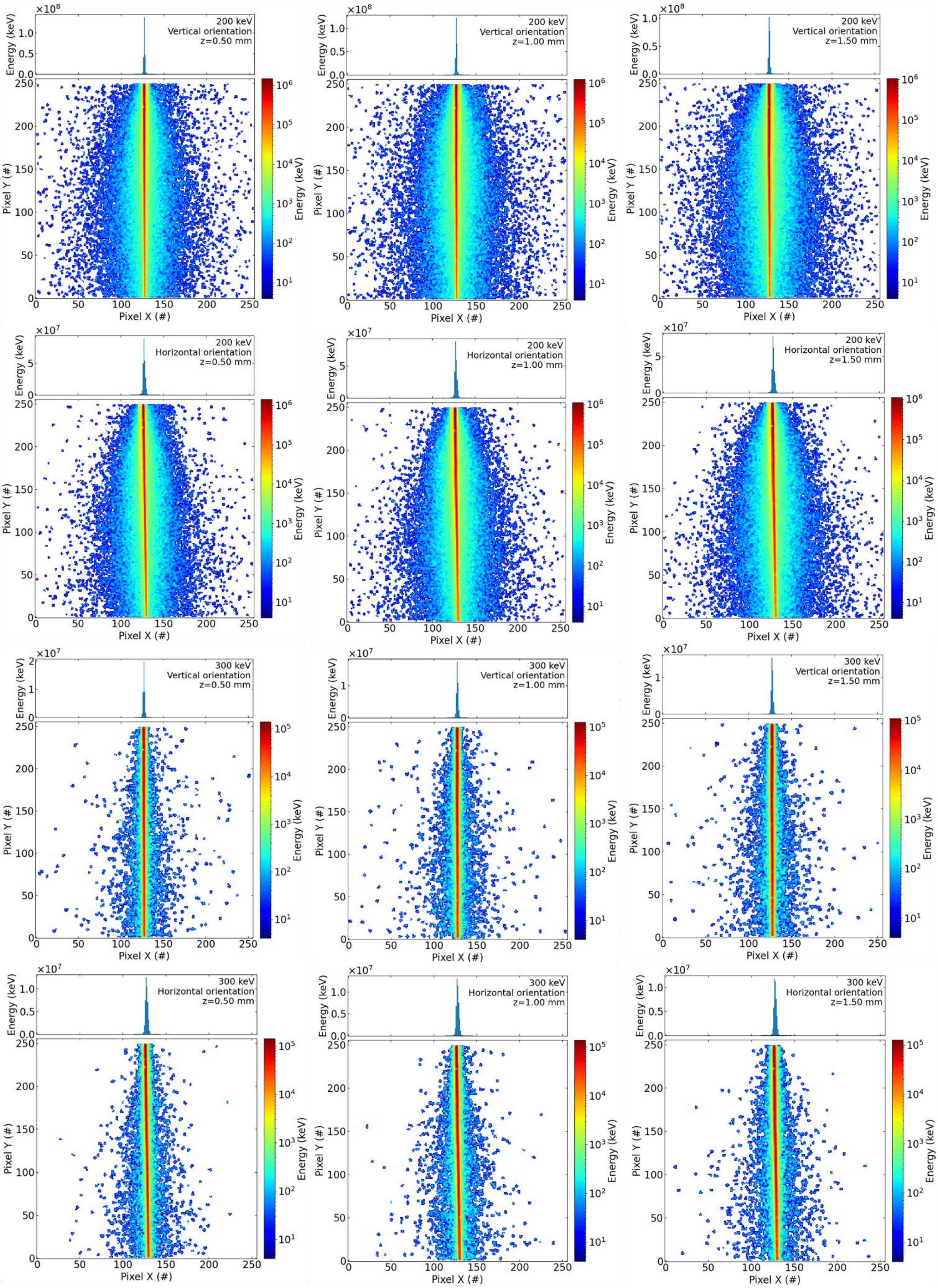

Fig. 2. Distributions of integrated energy deposited per pixel by gamma-ray single-site events measured with the CdTe-Timepix3 detector when irradiated by nearly 100% linearly polarized gamma-ray beams at 200 keV and 300 keV (1.0 min acquisition time). Irradiation at depths of 0.50 mm, 1.00 mm, and 1.50 mm, in both vertical and horizontal configurations.

To examine the evolution of the electron cloud as a function of interaction depth, $z$, we need an optimized event-selection procedure to identify full-energy, one-cluster, gamma-ray photoelectric absorption events (including Compton events within the same cluster) and to reject two-cluster events (Compton scattering or photoelectric absorption with separated fluorescence X-rays), one-cluster events without full energy (*e.g*., escape of fluorescence X-rays from the CdTe volume [20]), and other contributions that could contaminate the measured final electron cloud.

We apply a time-walk correction to each Timepix3 hit timestamp before proceeding, because the measured ToA marks the global comparator threshold crossing, which occurs later for lower-amplitude pulses [21] than for higher-amplitude pulses. We used the method described in [4,21,22] and took the pixel in the 4-pixel cluster with energy around 30 keV as our reference timestamp when irradiating the detector in the LIP laboratory with 59.5 keV gamma rays from an Am-241 source. For each 4-pixel cluster, we measure the time-walk delay for the other 3 pixels and, with sufficient gamma-ray event statistics, plot the measured time delays as a function of pixel energy (Fig. 3 left). We then calculate the medians of the time-walk delay distributions (Fig. 3 right) for each energy channel (0.5 keV bin) and fit them with the following empirical function, which allows us to estimate the time-walk delay as a function of energy for further time-walk corrections:

$$t_w(E) = \frac{a}{E-b} + c, \qquad 4.0 < E < 30 \text{ keV} \tag{1}$$

For the CdTe-Timepix3 detector used in the measurements, the fitted parameters were $a = (37.1 \pm 2.6)$ ns.keV, $b = (2.11 \pm 0.16)$ keV, and $c = (-1.25 \pm 0.18)$ ns (see Fig. 3, right).

In addition to the time-walk correction, other time corrections may be required (see [4,22]), such as the time offset and induction time for the hit pixels. The cluster reconstruction method relies on measuring time differences among the pixels that make up a cluster, and we assume a common time offset across all pixels, so we can ignore it. We also assume that, for energies below 30 keV, the time-walk correction accounts for the time delay due to the induction process, as in [4].

The first selection criterion is based on the coincidence time window used to assign a set of hit pixels (*i.e*., a cluster) to a single event type. A coincidence time window that is too narrow will exclude pixels at the edges of the charge cloud, thereby underestimating its spatial extent. A window that is too wide will include pixels from unrelated events and fluorescence X-ray contributions from multiple depths but read at neighboring pixels, artificially inflating the measured cloud width. We therefore optimized the coincidence time window by examining both the energy spectra and the number of valid one-cluster events across coincidence time windows from 5 to 110 ns.

Before the analysis described above, we applied a small energy correction to account for shifts of up to 10% in reconstructed energy due to depth-dependent charge loss, using data from [4] for depths $z$ within the 0.3–1.7 mm range. As expected for shorter coincidence time windows, the reconstructed energy spectra for all single-cluster events show a leftward tail of the total energy peak and a small, emerging secondary peak (see Fig. 4). The tail is consistent with excluding delayed peripheral hit pixels from the main photoelectron cluster. The secondary peak is more likely due to the subtraction of energy deposited by reabsorbed fluorescence X-rays in an adjacent neighborhood at a depth different from that of the gamma-ray absorption. The residual contribution from fluorescence X-ray escape from the detector volume is removed by the detector irradiation conditions: depth z within the 0.3–1.7 mm range, at least 300 μm from the anode and cathode electrodes; central pixel irradiation (around pixel #128) along the *X*-axis; and pixels along the *Y*-axis at least 330 μm from the surfaces (see Fig. 2)—where the escape probability is very low.

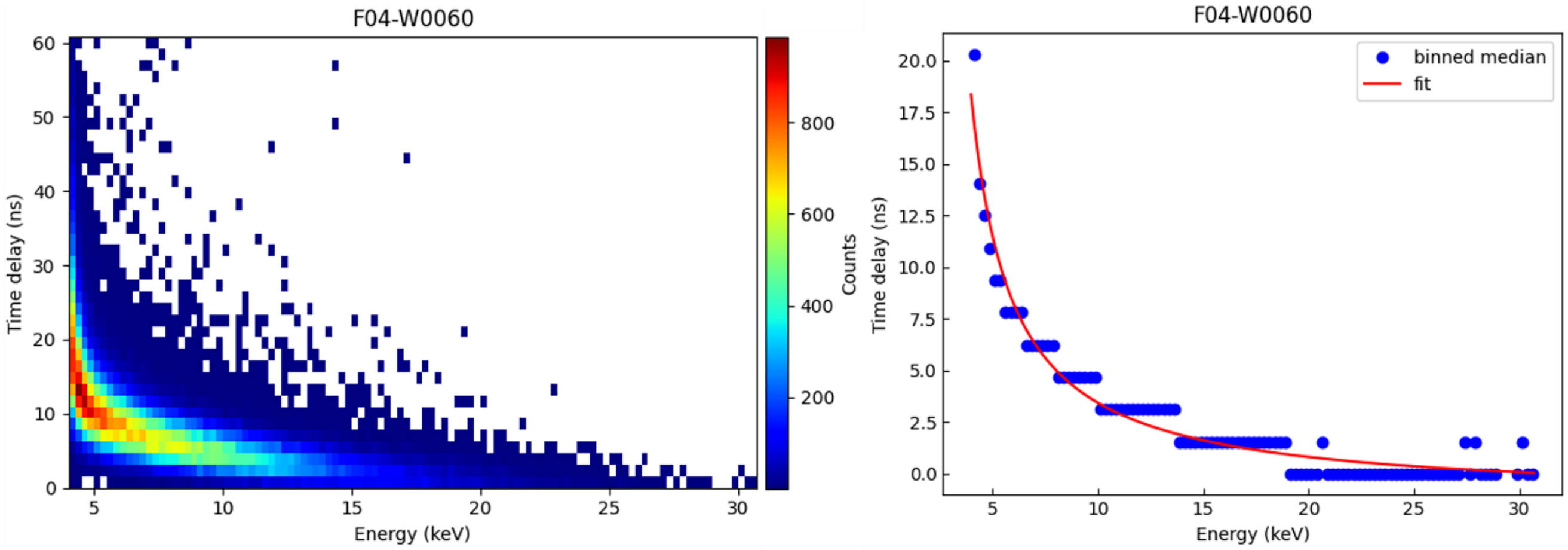

Fig. 3. Scatter plot of time-walk delays versus pixel energy (left). Medians of the time-walk delay distributions for each energy channel versus pixel energy (right). See Eq. 1 for the fit parameters.

As Fig. 4 shows, temporal discrimination is ineffective for fluorescence X-rays. This is due to the interaction mechanisms, the size of the gamma-ray photoelectron tracks (which is why the secondary peak is more distinct at 200 keV than at 300 keV), and the operating principle of the CdTe-Timepix3 detector. The detector's energy resolution also limits discrimination of the fluorescence X-ray signal. The 4.0 keV threshold also excludes peripheral pixels, which in turn reduces the reconstructed cluster size. This reduction can partly compensate for the small broadening caused by fluorescence X-ray reabsorption in the main cluster.

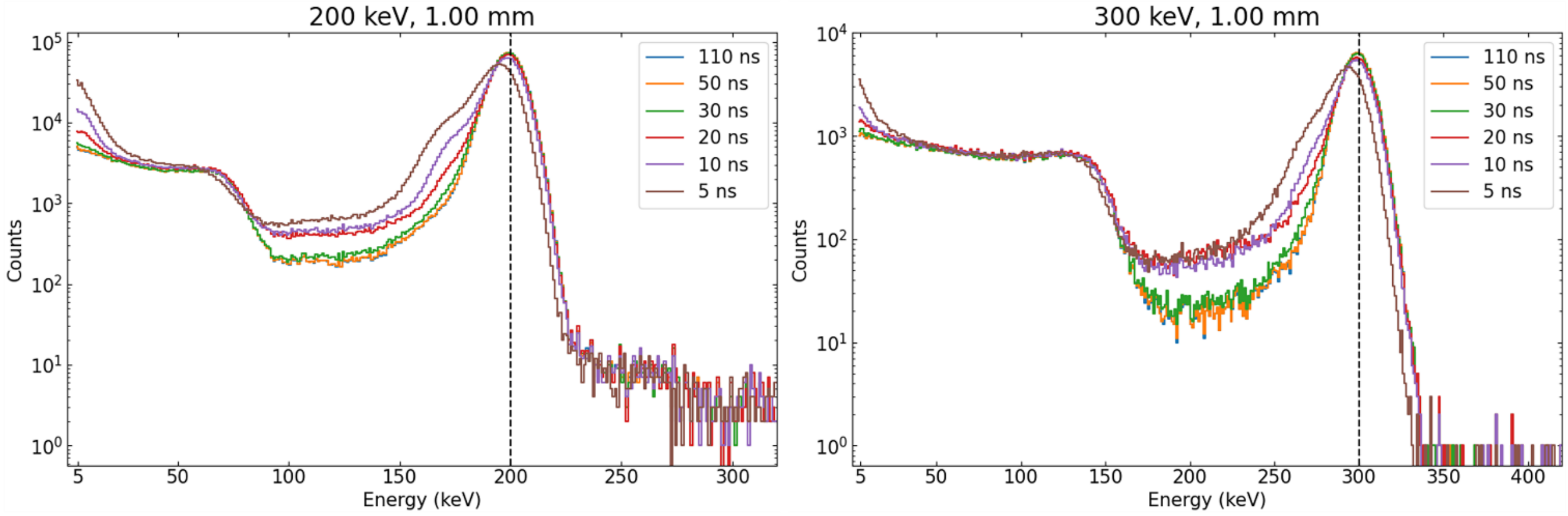

Fig. 4. Reconstructed energy spectra with all single-cluster events for several coincidence time windows for both gamma-ray beams. Vertical configuration at a depth $z = 1.00$ mm.

Nevertheless, as Fig. 5 shows, there is only a very small residual increase in the estimated effective transverse electron-cloud width (of order $\lessapprox 3\%$) when the coincidence time window is extended from 5 ns to 30 ns (so a window of 5–10 ns is essentially sufficient to capture the total effective transverse electron-cloud size for 200 keV and 300 keV; see methodology in subsection 2.2.2). In contrast, the fraction of valid single events increases dramatically, which is a key factor for detection efficiency. The fraction of valid single events and the estimated effective transverse electron-cloud width show little variation for coincidence windows of 30 ns or longer. We therefore chose a 30 ns window, which retains peripheral hits from the same single-cluster charge cloud while minimizing contributions from unrelated or secondary events.

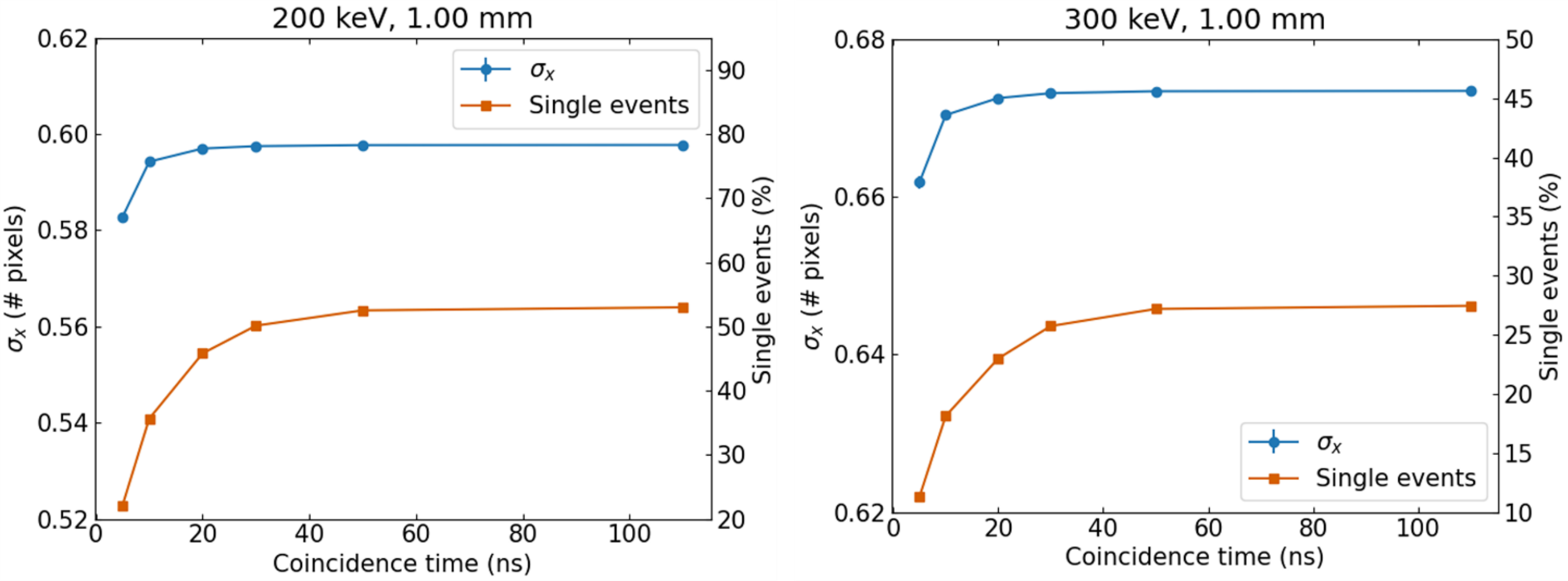

Fig. 5. Estimated effective transverse electron-cloud width along the *X*-axis and the corresponding fraction of valid single events versus the coincidence time window for both gamma-ray beams. Vertical configuration at depth $z$ = 1.00 mm.

The second selection criterion was to identify clusters consistent with full deposition of the incident gamma-ray energy (as illustrated in Fig. 5). Each retained cluster lies within an energy window centered on the corresponding beam energy and defined by the measured energy resolution ($E \pm FWHM$). The energy resolutions (*FWHM*) at 200 keV and 300 keV were 16.9 keV (8.4%) and 19.6 keV (6.5%), respectively (see Fig. 4). This selection removes single-cluster events with partial energy deposition, yielding a sample dominated by full-energy single-cluster events from photoelectric absorption.

We also used the spatial distribution of energy deposited in each cluster to determine its two-dimensional (2D) barycenter (centroid) from energy-weighted pixel positions. We then applied a geometric consistency criterion by comparing the barycenter position with that of the most energetic irradiated pixel along the *X*-axis. We rejected clusters in which the reconstructed barycenter was more than one pixel from the irradiated pixel. This criterion suppresses single-cluster events with spatially inconsistent charge distributions.

The event selection criteria outlined above are designed to isolate the intrinsic charge-cloud physics of photoelectric absorption events in the pixelated CdTe-Timepix3 detectors by rejecting multi-site interactions, *e.g.*, Compton scattering events (with a Compton electron cluster separated from the photoelectron cluster), and photoelectric events (with a fluorescence X-ray absorption cluster separated from the main photoelectron cluster). In summary, the event-selection items discussed (photoelectric event selection, event rejection, escape peaks, fluorescence rejection, timing effects, edge effects, and threshold effects) all increase confidence in the measurements presented below.

### 2.2.2. The transverse electron-cloud width measurement

To quantify how the charge-cloud dimensions depend on interaction depth $z$, we proceeded as follows. For the selected one-cluster events, we reconstructed the deposited-energy distributions using a barycenter-aligned projection technique and fitted them with an integrated Gaussian. From the fit, we extracted the effective transverse electron-cloud width as the standard deviation of the equivalent Gaussian energy (charge) distribution.

In the barycenter-aligned projection method, we aligned selected clusters to their energy-weighted barycenter (centroid) before accumulating their 2D deposited-energy distributions and projecting them onto the *X*- and *Y*-axes. For each interaction depth $z$, we translated each cluster that met the common event selection criteria so that its energy-weighted barycenter was at the origin. For the pixel *i* in cluster *k*, the translated coordinates $(x'_{k,i}, y'_{k,i})$ were defined as:

$$x'_{k,i} = x_{k,i} - \bar{x}_k \quad \therefore \quad y'_{k,i} = y_{k,i} - \bar{y}_k \quad \therefore \quad \bar{x}_k = \sum_i \frac{E_{k,i}}{E_k} x_{k,i} \quad \therefore \quad \bar{y}_k = \sum_i \frac{E_{k,i}}{E_k} y_{k,i} \quad \therefore \quad E_k = \sum_i E_{k,i} \tag{2}$$

with $(\bar{x}_k, \bar{y}_k)$ the barycenter coordinates of cluster *k*; $E_{k,i}$, the energy deposited in pixel *i* of cluster *k*, with coordinates $(x_{k,i}, y_{k,i})$; and $E_k$, the energy of cluster *k*. The translation preserved the relative positions of the pixels and the orientation of each cluster with respect to the detector's *X*- and *Y*-axes.

The barycenter-aligned projection method imposes no requirement for any fine geometric selection of the cluster positions (the clusters can be anywhere in the *XY* plane), as the accumulated 2D energy (charge) distributions are completely independent of the inclination of the incident gamma-ray beam (with respect to the *Y*-axis in the *XY* plane) or of the beam square size of 10 µm × 10 µm which is imprinted in the *XZ* lateral plane (along the *X*-axis). In addition, gamma-ray interactions can occur anywhere within a pixel, but subpixel position resolution (as observed from the single-cluster barycenter distributions along the *X*- and *Y*-axes; data not shown; see also [23]) enables precise determination of each cluster's charge barycenter. Aligning the clusters at their energy-weighted barycenters provides a common reference point for comparing and combining their spatial profiles, yielding a more well-defined energy distribution profile for more accurate estimation of the effective transverse charge-cloud width.

Fig. 6 shows examples of the 2D accumulated energy distributions for the aligned clusters at 200 keV and 300 keV. The 1D energy histograms for projections along the *X*- and *Y*-axes are obtained by summing along the respective orthogonal coordinate. Barycenter alignment introduces subpixel offsets between cluster grids, allowing the combined energy distribution to be sampled at intervals smaller than the detector pixel pitch. We used a bin width of 0.25 pixels along both axes ($w = 13.75$ µm). At each interaction depth, *z*, we fit the accumulated 1D energy histograms along the *X*- and *Y*-axes (normalized to the total number of clusters selected; see Fig. 7) with respective integrated Gaussian functions (expressed analytically in terms of the error function). As an example, for the *X*-axis is:

$$f(x) = A\,\sigma\sqrt{\frac{\pi}{2}} \left[ erf\left( \frac{x + \frac{w}{2} - \mu}{\sqrt{2}\,\sigma} \right) - erf\left( \frac{x - \frac{w}{2} - \mu}{\sqrt{2}\,\sigma} \right) \right] + B \tag{3}$$

where *x* is the bin center coordinate; $A$, $\mu$, and $\sigma$, are the equivalent Gaussian distribution parameters: amplitude (maximum height), mean (center), and standard deviation (width), respectively; and $B$ is the baseline (constant background). We then used the fitted $\sigma$ as the characteristic effective transverse electron-cloud width ($\sigma_x$ for the *X*-axis or $\sigma_y$ for the *Y*-axis) at each interaction depth, *z*. The equivalent Gaussian area gives the average energy, $\bar{E}_{ev}$, of the selected single-cluster events, where $\bar{E}_{ev} = A\,\sigma\,\sqrt{2\pi}$ (≈ 200 keV or ≈ 300 keV).

The full effective transverse electron-cloud width, $\sigma_T$, in the *XY* readout plane, results from the combination of the *X*- and *Y*-width parameters ($\sigma_x$ and $\sigma_y$):

$$\sigma_T = \left( \sigma_x^2 + \sigma_y^2 \right)^{\frac{1}{2}} \tag{4}$$

And finally, the maximum effective charge-cloud radius, $r_{max}$, in the *XY* readout plane, assuming an approximately isotropic Gaussian 2D charge distribution ($\sigma_x \approx \sigma_y$), thus accounting for 98.9% of the electron-cloud total charge, could be estimated by:

$$r_{max} \approx 3\sqrt{2}\sigma_x \approx 3\sqrt{2}\sigma_y \tag{5}$$

a practical parameter that enables us to quantify single-cluster sizes for subsequent analysis.

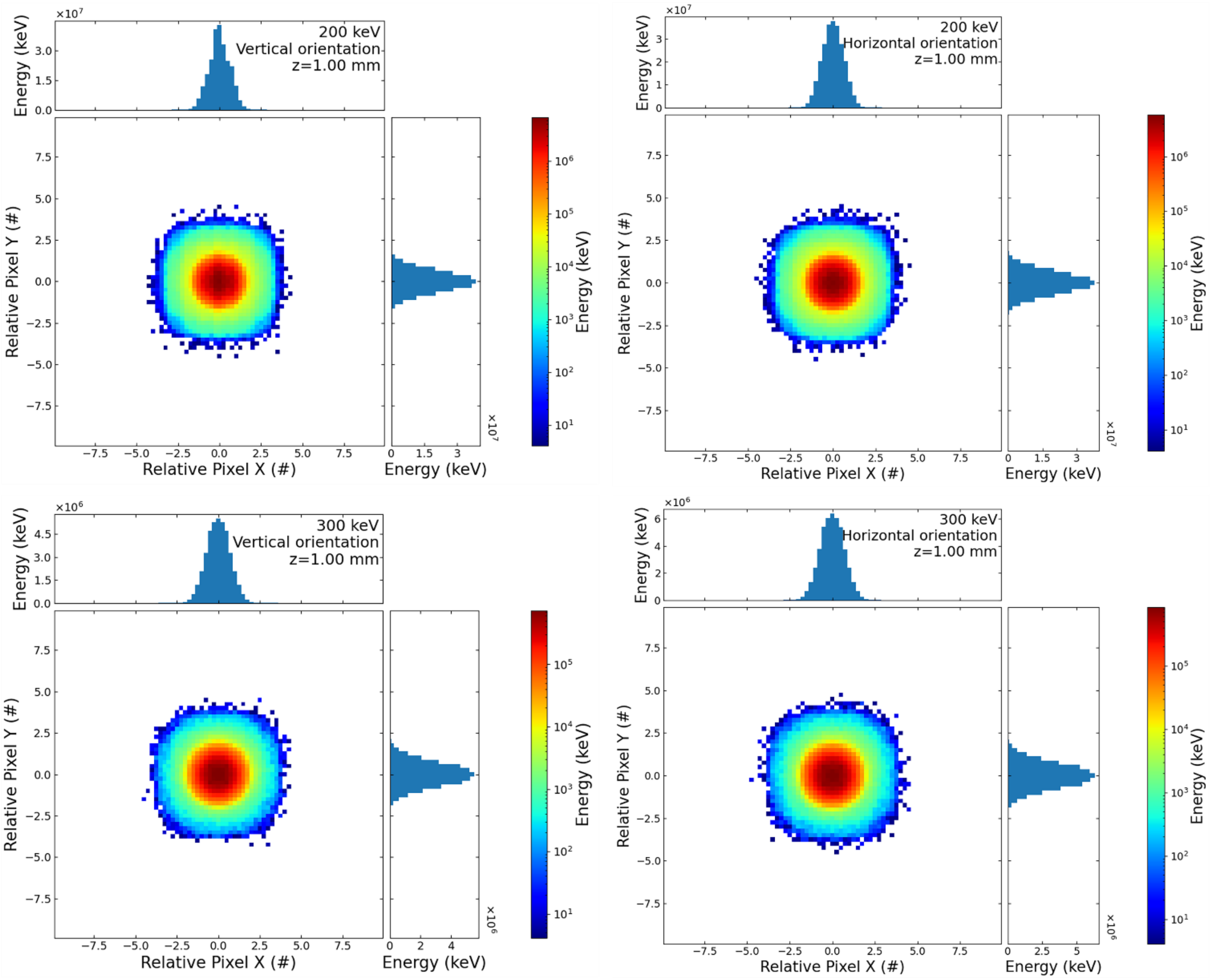

Fig. 6. 2D distributions of integrated energy per bin for selected aligned clusters (including the 1D integrated energy per bin for the *X*- and *Y*-axes projections), for both gamma-ray beams, and for both vertical and horizontal configurations, at an irradiation depth $z$ = 1.00 mm.

## 2.3. Model for electron-cloud size

To model the electron-cloud size measured at the pixelated anode of the CdTe-Timepix3 detector, we assume that several contributions to charge-cloud broadening are symmetric and independent. The overall response along the Cartesian *X*-, *Y*-, and *Z*-axes approximates a Gaussian with the respective standard deviations, $\sigma$ (*i.e.*, $\sigma_x$, $\sigma_y$, and $\sigma_z$) as a measure of the effective electron-cloud width. For each direction and for each depth, $z$, the $\sigma$ value could be obtained from the quadrature sum of the individual contributions:

$$\sigma^2(z) = \sigma_{dif}^2 + \sigma_{phe^-+rep}^2 + \sigma_{det}^2 + \sigma_{beam}^2 \tag{6}$$

with the intrinsic contributions: $\sigma_{dif}$, thermal diffusion effects; and $\sigma_{phe^-+rep}$, initial extension of the photoelectron track and Coulomb repulsion effects. And the extrinsic contributions: $\sigma_{det}$, detector pixel/electronics effects; and $\sigma_{beam}$, gamma-ray beam size effects.

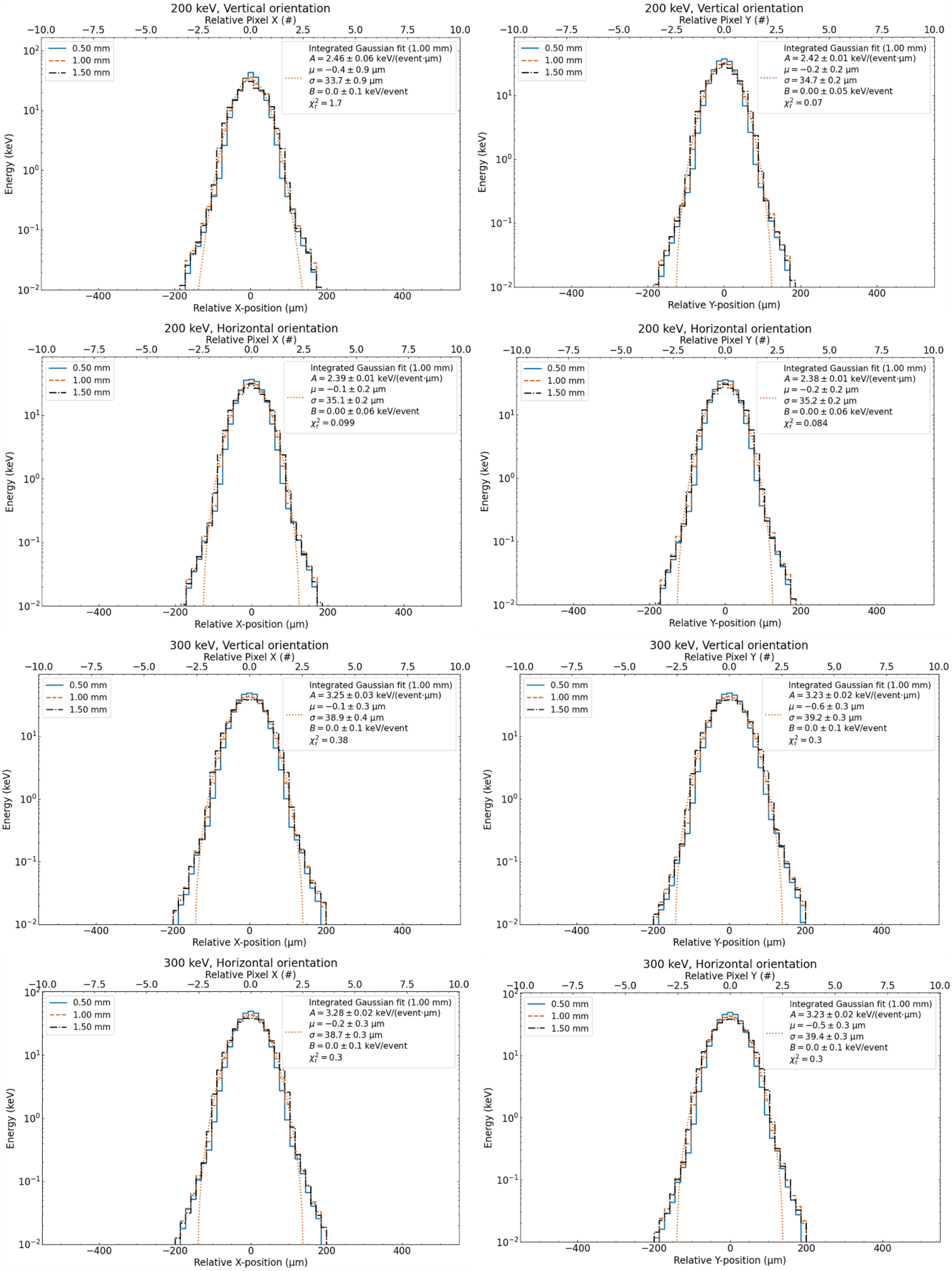

Fig. 7. 1D integrated energy per pixel along the *X*- and *Y*-axes, normalized to the total number of selected clusters (including the integrated Gaussian fits at $z = 1.00$ mm), for both gamma-ray beams. Irradiation depths $z = 0.50$ mm, 1.00 mm, and 1.50 mm for both vertical and horizontal configurations.

For the contribution $\sigma_{det}$, the simple estimate based on bin width is valid only for a uniform charge distribution within the bin and when the position is assigned to the bin center. The integrated Gaussian fits (see subsection 2.2.2) explicitly account for the finite bin width and therefore do not rely on such crude estimates. The detector response depends on several factors, including the true electron-cloud size, the subpixel centroid (barycenter), the energy threshold, event multiplicity, electronic noise, energy calibration, timing corrections and weighting potential (electrode pixel geometry). Our methodology (see subsections 2.2.1 and 2.2.2) was designed to minimize the influence of most of these factors on the measured transverse electron-cloud width along both axes. We then interpret the measured transverse widths as primarily reflecting the intrinsic formation and transport of the charge cloud, with residual detector-response effects as a secondary contribution.

For the contribution $\sigma_{beam}$, we assumed that the 10 μm × 10 μm gamma-ray beam imprinted in the *XZ* lateral plane (along the *X*- and *Z*-axes) is approximately uniform and contributes $\sigma_{beam} = \frac{10}{\sqrt{12}} \approx 2.9$ μm in each direction. However, as explained in subsection 2.2.2, we discard this term by using barycenter-aligned projections in transverse measurements.

The electron-hole pairs created along the photoelectron track give the charge cloud a finite initial size. Their 3D distribution is established within a sub-nanosecond timescale following photoelectric absorption, as the photoelectron comes to rest and the charge-carrier distribution forms [17,24,25]. For elongated tracks, the initial electron cloud can be treated as a uniformly charged ellipsoid. Even if the initial distribution is spherical, the external electric field will separate the electron-hole pairs within the first nanoseconds, resulting in a narrower, deformed distribution along the *Z*-axis [7]. At this point, it must be highlighted that, in CdTe, using a practical approach with photoelectron energies, $E_{phe^-}$ ≈ 175 keV and ≈ 275 keV (for gamma-ray beams with 200 keV and 300 keV, respectively), the respective calculated CSDA ranges are ≈ 110 μm and ≈ 220 μm [17,25].

The orientation of gamma-ray polarization relative to the *X*- and *Z*-axes (in the *XZ* lateral plane) may introduce additional physical asymmetry in the initial charge distribution due to the azimuthal distribution of *K*-shell photoelectron emission, which peaks along the polarization direction [26] (coinciding with the *X*- and *Z*-axes for the horizontal and vertical configurations, respectively, see Fig. 1). Nevertheless, multiple scattering of photoelectrons in CdTe (a high-Z material) will strongly reduce this effect [26], making it very difficult to observe the ellipsoid semi-axis collinear with the polarization as larger than the other two semi-axes. In summary, photoelectrons from the 200 and 300 keV beams lose energy mainly through collisions with atomic electrons, since bremsstrahlung losses are insignificant. Elastic scattering by nuclei transfers minimal energy per collision, but multiple scattering strongly influences the size of the initial charge cloud [24].

Therefore, the initial charge cloud could be represented by a uniform ellipsoid with semi-axes $A_0$, $B_0$, and $C_0$, along the detector's *X*-, *Y*- and *Z*-axes, respectively:

$$\frac{x^2}{A_0^2} + \frac{y^2}{B_0^2} + \frac{z^2}{C_0^2} \leq 1 \tag{7}$$

with the respective initial variances given by:

$$\sigma_{x,0}^2 = \frac{A_0^2}{5} \quad \therefore \quad \sigma_{y,0}^2 = \frac{B_0^2}{5} \quad \therefore \quad \sigma_{z,0}^2 = \frac{C_0^2}{5} \tag{8}$$

since the projections of the ellipsoidal 3D uniform charge distribution onto detector Cartesian axes are parabolic.

With respect to the Coulomb repulsion effect in the uniformly charged ellipsoidal distribution, we have an expanding ellipsoid (uniformly charged ellipsoid), with the corresponding time-expanding semi-axes, $A(t)$, $B(t)$, and $C(t)$ [7]:

$$A(t) = A_0 \left(1 + \frac{3\mu_e N e}{4\pi A_0 B_0 C_0 \varepsilon} t\right)^{\frac{1}{3}} \quad \therefore \quad B(t) = B_0 \left(1 + \frac{3\mu_e N e}{4\pi A_0 B_0 C_0 \varepsilon} t\right)^{\frac{1}{3}} \quad \therefore \quad C(t) = C_0 \left(1 + \eta \frac{3\mu_e N e}{4\pi A_0 B_0 C_0 \varepsilon} t\right)^{\frac{1}{3}} \tag{9}$$

where $t$ is the drift time, and the respective time-dependent variances are given by:

$$\sigma_x^2(t) = \frac{A^2(t)}{5} \quad \therefore \quad \sigma_y^2 = \frac{B^2(t)}{5} \quad \therefore \quad \sigma_z^2 = \frac{C^2(t)}{5} \tag{10}$$

where $N$ is the average number of electron-hole pairs generated by the gamma-ray with energy, $E$ ($N = \frac{E}{w}; w = 4.43$ eV/pair [24,27]); $e$ is the magnitude of the electron charge; $\varepsilon$ is the electrical permittivity of CdTe ($\varepsilon = \varepsilon_r \varepsilon_0 = 10.9\, \varepsilon_0 = 9.65 \times 10^{-13}$ $CV^{-1}cm^{-1}$ [24,27]); $\mu_e$ is the electron mobility in CdTe ($\mu_e \approx (1.05 \pm 0.01) \times 10^3$ $cm^2V^{-1}s^{-1}$), which in this work we have determined from the experimental value of the electron drift velocity; and $\eta \leq 1$ is a dimensionless positive parameter which quantifies the relative contribution of repulsion-driven growth to the longitudinal broadening as opposed to the transverse broadening. In a drifting cloud under an external electric field, the cloud is continuously pulled along the field direction, so the transverse directions are subject to pure repulsion and diffusion. At the same time, the drift compresses the cloud longitudinally.

The variances in Eq. 10 measure $\sigma_{phe^-+rep}^2$ along the Cartesian *X*-, *Y*-, and *Z*-axes. Thermal diffusion also broadens the charge distribution. So, considering two electron diffusion coefficients, the transverse coefficient $D_T$ and the longitudinal coefficient $D_L$, the variances along the *X*-, *Y*-, and *Z*-axes (all intrinsic contributions included) are:

$$\sigma_x^2(t) = 2D_T t + \frac{A^2(t)}{5} \quad \therefore \quad \sigma_y^2(t) = 2D_T t + \frac{B^2(t)}{5} \quad \therefore \quad \sigma_z^2(t) = 2D_L t + \frac{C^2(t)}{5} \tag{11}$$

Since in our experiment, the interaction depth, $z$, is known, *i.e.*, the drift distance, the drift time, $t = \frac{z}{v_d}$, and the above expressions can be written as:

$$\sigma_x^2(z) = \frac{2D_T}{v_d} z + \frac{A_0^2}{5} (1 + \alpha z)^{\frac{2}{3}} \quad \therefore \quad \sigma_y^2(z) = \frac{2D_T}{v_d} z + \frac{B_0^2}{5} (1 + \alpha z)^{\frac{2}{3}} \quad \therefore \quad \sigma_z^2(z) = \frac{2D_L}{v_d} z + \frac{C_0^2}{5} (1 + \eta\alpha z)^{\frac{2}{3}} \tag{12}$$

with the positive parameter $\alpha$ [$cm^{-1}$] given by:

$$\alpha = \frac{3\mu_e N e}{4\pi\varepsilon v_d A_0 B_0 C_0} = \left(\frac{Ne}{\frac{4\pi}{3} A_0 B_0 C_0}\right) \frac{\mu_e}{\varepsilon v_d} = \rho \frac{\mu_e}{\varepsilon v_d} \approx \rho \frac{1.05 \times 10^3}{9.65 \times 10^{-13} \times 1.57 \times 10^6} \approx \rho[\mathrm{C\ cm^{-3}}]\ 6.93 \times 10^8 [\mathrm{cm^2 C^{-1}}] \tag{13}$$

A repulsion expansion coefficient for any direction that measures the relative volumetric growth rate per unit drift distance. It depends on the total charge deposited, the dimensions and shape of the initial charge cloud, and the intensity of the external electric field, $E_z$. In Eq. 13, $\rho$ is the charge density of the initial uniform photoelectron charge distribution (which should not depend on the irradiation configuration, as well as the parameter $\alpha$).

Another repulsion expansion coefficient, $\beta$ [$s^{-1}$], which is a more general parameter (independent of the intensity of the external electric field, $E_z$) and characterizes the repulsion-driven expansion per unit drift time, is given by (see Eq. 9, above):

$$\beta = \frac{3\mu_e N e}{4\pi\varepsilon A_0 B_0 C_0} = \left(\frac{Ne}{\frac{4\pi}{3} A_0 B_0 C_0}\right) \frac{\mu_e}{\varepsilon} = \rho \frac{\mu_e}{\varepsilon} \approx \rho \frac{1.05 \times 10^3}{9.65 \times 10^{-13}} \approx \rho[\mathrm{C\ cm^{-3}}]\ 1.09 \times 10^{15} [\mathrm{cm^3 C^{-1} s^{-1}}] \tag{14}$$

Also, we may write the expressions of parameter $\alpha$ for gamma-ray beams with 200 keV and 300 keV (see Eq. 13, above) as:

$$\alpha_{200\ \mathrm{keV}} \approx \frac{1.197 \times 10^{-6}\ [\mathrm{cm^2}]}{(A_0 B_0 C_0)_{200\ \mathrm{keV}}} \quad \therefore \quad \alpha_{300\ \mathrm{keV}} \approx \frac{1.795 \times 10^{-6} [\mathrm{cm^2}]}{(A_0 B_0 C_0)_{300\ \mathrm{keV}}} \tag{15}$$

For the cases where $\alpha z \leq 1$, the variances in Eq. 12 can be written as:

$$\sigma_x^2(z) = \frac{A_0^2}{5} + \left(\frac{2D_T}{v_d} + \frac{2A_0^2\,\alpha}{15}\right) z - \frac{A_0^2\,\alpha^2}{45} z^2 + \frac{4A_0^2\,\alpha^3}{405} z^3 + \cdots \tag{16}$$

$$\sigma_y^2(z) = \frac{B_0^2}{5} + \left(\frac{2D_T}{v_d} + \frac{2B_0^2\,\alpha}{15}\right) z - \frac{B_0^2\,\alpha^2}{45} z^2 + \frac{4B_0^2\,\alpha^3}{405} z^3 + \cdots \tag{17}$$

$$\sigma_z^2(z) = \frac{C_0^2}{5} + \left(\frac{2D_L}{v_d} + \frac{2C_0^2\,\eta\alpha}{15}\right) z - \frac{C_0^2\,(\eta\alpha)^2}{45} z^2 + \frac{4C_0^2\,(\eta\alpha)^3}{405} z^3 + \cdots \tag{18}$$

where the first-order growth coefficient for each squared width equals the sum of the diffusion and repulsion contributions. Moreover, the three repulsion terms need not be equal, since the internal electric field of an ellipsoidal charge distribution differs along each axis.

Nevertheless, the two expansion processes are not independent, as the approximations above assume. Therefore, it would be inaccurate to add the diffusion and repulsion widths in quadrature. Repulsion depends on charge density, which diminishes as the initial charge distribution expands. Benoit–Hamel [7] model this evolution by assuming that the combined effect of diffusion and electrostatic repulsion can be treated as pure diffusion with an effective diffusion coefficient that accounts for the diffusion-induced reduction in repulsion strength. That said, several prior comparisons have shown that adding the diffusion and repulsion contributions in quadrature leads to significant deviations in the predicted electron-cloud width only at drift times above 200 ns [7,8,10]. In our case, the maximum drift time was on the order of 100 ns. As the product $\alpha z$ decreases, the two models therefore tend toward one another, and we observe a linear approximation for the drift distance $z$.

## 3. Results and discussion

For each drift distance, $z$, we extracted the effective transverse electron-cloud widths, $\sigma_x$ and $\sigma_y$, from the 1D energy histograms of projections along the *X*- and *Y*-axes, respectively (see Fig. 7 above). Fig. 8 shows the effective transverse electron-cloud widths as a function of drift distance for the two irradiation configurations (vertical and horizontal) and for 200 and 300 keV gamma-ray beams. At 200 keV, we measured $\sigma_x$ and $\sigma_y$ within the range of ≈ 25–40 μm, whilst at 300 keV, within the range of ≈ 31–44 μm, for drift distances, $z$, in the range of 0.3–1.7 mm (drift time in the range of 19–108 ns). We also note that there is no obvious difference between the widths, $\sigma_x$ and $\sigma_y$, at each irradiation configuration, and between the vertical and horizontal configurations (apart from the $\sigma_x$ values in the vertical configuration at 200 keV for $z$ in the range of 0.3–0.7 mm, which have larger uncertainties), which suggests that there is no clear distinction between the two configurations, as multiple scattering along the photoelectron track limits sensitivity to gamma-ray polarization as a result of photoelectric absorption (as discussed in section 2.3 [26]).

From the trend in the graphs (Fig. 8), we can extrapolate to $z = 2.00$ mm to obtain the maximum effective transverse electron-cloud widths ($\sigma_x \approx \sigma_y$) of ~ 42 μm and ~ 46 μm, respectively, for the 200 and 300 keV gamma-ray beams. Using Eq. 4, we estimate the full effective transverse electron-cloud width, $\sigma_T$, as ~ 59 μm and ~ 65 μm, respectively. Finally, using Eq. 5, the maximum effective charge-cloud radius, $r_{max}$, in the *XY* readout plane is ~177 μm and ~ 195 μm, respectively.

Starting from the electron-cloud model introduced in Section 2.3, we analyzed the effective transverse electron-cloud squared widths. Fig. 9 shows the squared widths versus the drift distance, $z$, for each energy and for the two irradiation configurations, vertical and horizontal. The data show linear behavior with drift distance, $z$, up to approximately 1.00–1.10 mm, followed by a downward deviation at larger $z$ values. We therefore applied linear fits to the squared width data up to $z$ = 1.10 mm (drift time until 70 ns), yielding $R^2$ values within the range ≈ 0.993–0.997, for the two energies and the two irradiation configurations. We have also correlated the fitted slopes and $y$-intercepts (the $m$ and $b$ parameters, respectively) with the electron-cloud model (see Eqs. 16–17), from which we can estimate several useful photoelectron track electron-cloud physical parameters: the initial semi-axes, $A_0$ and $B_0$, directly from the parameter $b$, and then $C_0$ from Eq. 15 using the repulsion expansion coefficient $\alpha$, which was previously estimated from the parameter $m$. We have also estimated the weight of the repulsion contribution, $W_R$, to the first-order growth coefficients of the squared widths.

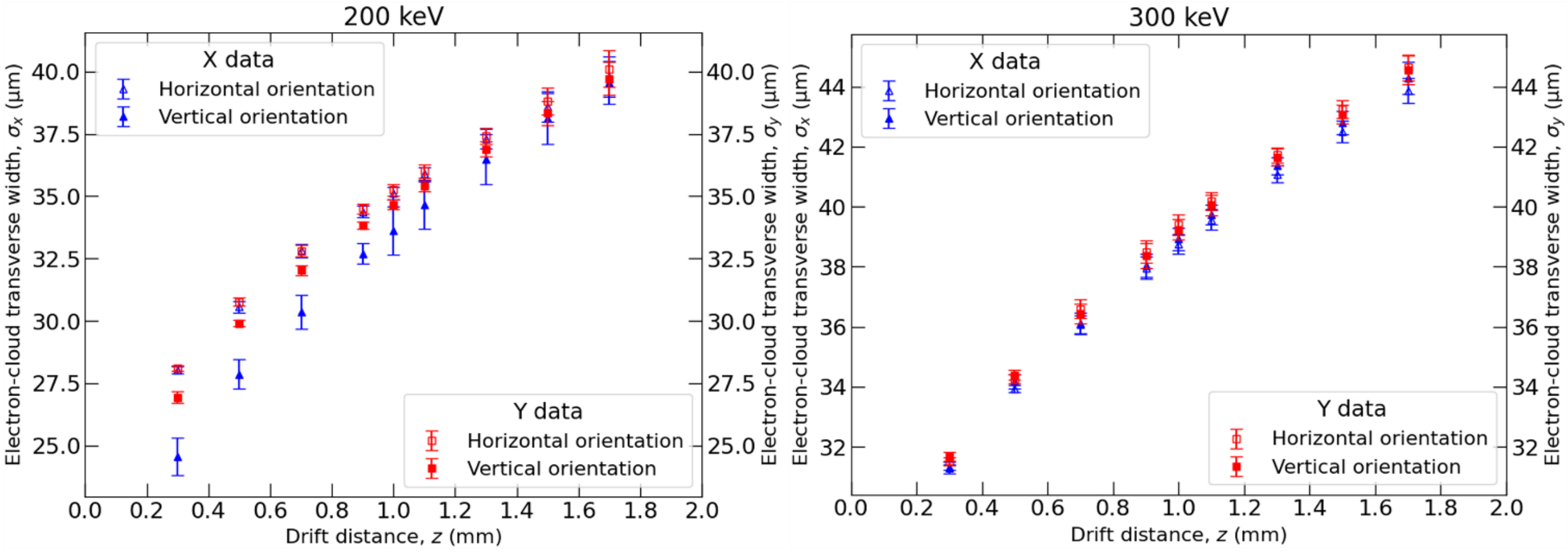

Fig. 8. Effective transverse electron-cloud widths versus drift distance for the two irradiation configurations (vertical and horizontal) and for 200 keV and 300 keV gamma-ray beams.

Since the slopes had two contributions (diffusion and repulsion) and the latter was also a function of the respective initial semi-axis, the diffusion contribution in Eqs. 16–17 was calculated from the electron transverse diffusion coefficient, $D_T$, via the Einstein relation and the independently measured electron mobility:

$$D_T = \mu_e \frac{kT}{e} \approx (1.05 \pm 0.01) \times 10^3 \text{cm}^2\text{V}^{-1}\text{s}^{-1} \frac{8.617 \times 10^{-5} \text{eV K}^{-1}\ 301\ \text{K}}{e} \approx 27.2 \pm 0.2\ \text{cm}^2\text{s}^{-1} \tag{19}$$

where $k$ is the Boltzmann constant, $T$ is the CdTe temperature in Kelvin, $\mu_e$ is the electron mobility in CdTe, and $e$ is the magnitude of the electron charge. Thus, $\frac{2D_T}{v_d} \approx (3.47 \pm 0.03) \times 10^{-4}$ mm. The electron mobility, $\mu_e$ was calculated from the electron drift velocity, $v_d = \mu_e E_z$, with $E_z$ the intensity of the external electric field, which is approximately constant [4] within the CdTe detector (with $E_z$ ≈ 1.5 kV/cm). We determined the experimental electron drift velocity using our CdTe-Timepix3 detector under nominal conditions (bias voltage of –300 V, an energy threshold of 4.0 keV, and a temperature of ≈ 28 ºC): $v_d \approx 15.7 \pm 0.1$ μm/ns, using the method described in [4,21,22] for throughgoing muon tracks.

At 200 keV and 300 keV, we obtained values for $A_0$ and $B_0$ within ≈ 53–55 μm (apart from the vertical configuration at 200 keV, where the $A_0$ value was ≈ 45.8 ± 2.7 μm) and within ≈ 61–63 μm, respectively. The weight of the repulsion contribution, $W_R$, to the first-order growth coefficients along the $X$- and $Y$-axes was within ≈ 46–47% (except for the vertical configuration at 200 keV, along the $X$-axis, which is ≈ 51.1 ± 9.5%) and within ≈ 53–57%, respectively (see Table 1).

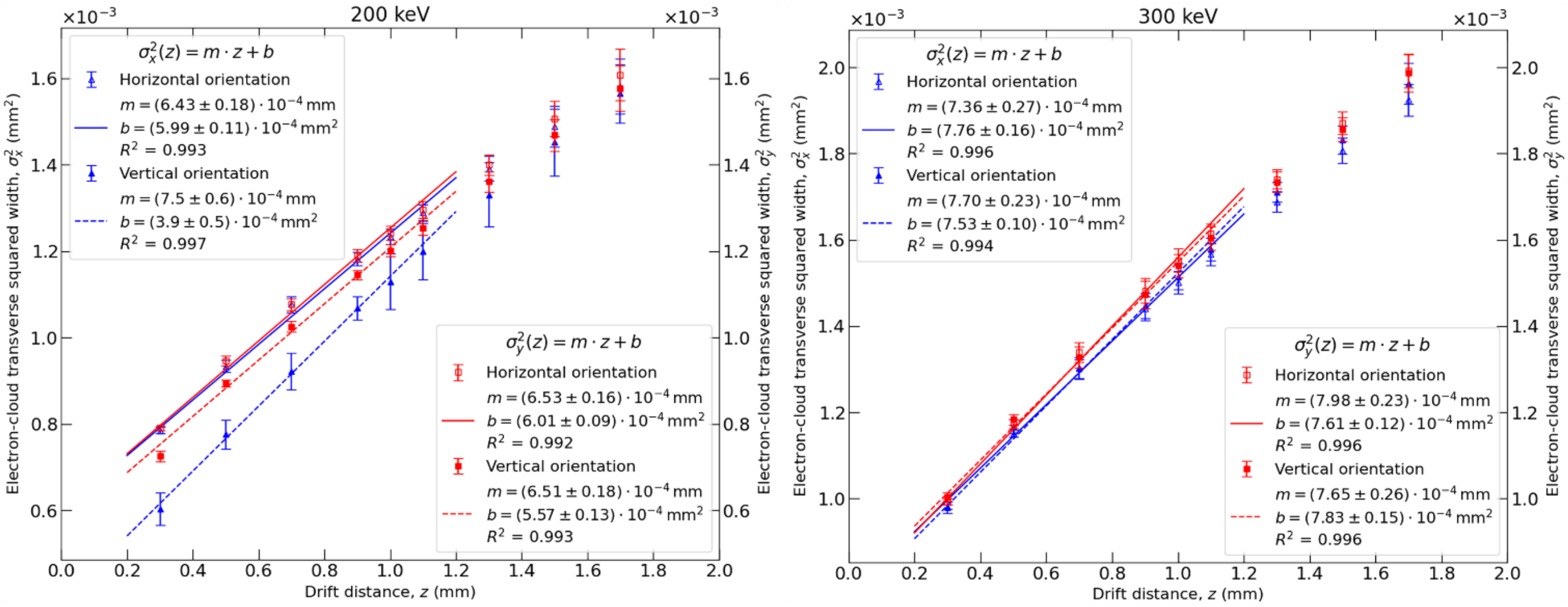

Fig. 9. Effective transverse electron-cloud squared widths versus drift distance for the two irradiation configurations (vertical and horizontal) and for 200 keV and 300 keV gamma-ray beams. The respective linear fits are also shown.

Then, using Eqs. 16–17, we estimated the repulsion expansion coefficient $\alpha$. For each irradiation configuration, we extracted two values of $\alpha$ from the data of $\sigma_x$ and $\sigma_y$. At 200 keV, we obtained values in the range of ≈ 0.74–0.76 $mm^{-1}$ for the horizontal configuration, and in the vertical configuration we obtained ≈ 1.30 ± 0.26 $mm^{-1}$ for the *X*-axis and ≈ 0.82 $mm^{-1}$ for the *Y*-axis. At 300 keV we obtained values in the range of ≈ 0.75–0.89 $mm^{-1}$ for the two irradiation configurations (see Table 1).

The larger deviations observed for the *X*-axis data in the vertical configuration, compared with the horizontal configuration (see Table 1), may be due to the 200 keV gamma-ray beam striking the pixel edges. This can degrade spatial resolution when determining the barycenter of the charge clusters, leading to less accurate and less reliable transverse widths in the *X* direction.

To estimate the baseline value, $C_0$, for the initial semi-axis, from Eq. 15, we took the variance-weighted average of the $\alpha$ values for each irradiation configuration. At 200 keV, this gave $\bar{\alpha}_{\text{Conf.}} \approx 0.754 \text{ mm}^{-1}$ and $\bar{\alpha}_{\text{Conf.}} \approx 0.837 \text{ mm}^{-1}$, for the horizontal and vertical configurations, respectively. The corresponding $C_0$ values were ≈ 53 μm and ≈ 59 μm. Hence, at 200 keV, the initial semi-axes ($A_0$, $B_0$, $C_0$) for the horizontal and vertical configurations were ≈ (55, 55, 53) μm and ≈ (46, 53, 59) μm, respectively. The same procedure at 300 keV gives $\bar{\alpha}_{\text{Conf.}} \approx 0.830 \text{ mm}^{-1}$ and $\bar{\alpha}_{\text{Conf.}} \approx 0.824 \text{ mm}^{-1}$, for the horizontal and vertical configurations, respectively. The corresponding $C_0$ values were ≈ 56 μm and ≈ 57 μm, respectively. Hence, at 300 keV, the initial semi-axes ($A_0$, $B_0$, $C_0$) for the horizontal and vertical configurations were ≈ (62, 62, 56 μm) μm and ≈ (61, 63, 57) μm, respectively (see Table 1).

The repulsion expansion coefficient $\alpha$ scales with the initial charge density, $\rho$ (which, in turn, should be independent of the irradiation configuration) because the electron drift velocity $v_d$ is constant in this experiment (see Eq. 13). Hence $\alpha$ (and $\rho$) can depend only on the gamma-ray beam energy. For each energy, we calculated the repulsion expansion coefficient $\alpha$ as the variance-weighted average of the four $\alpha$ values. This gives $\bar{\alpha}_{\text{E}} \approx 0.777 \text{ mm}^{-1}$ and $\bar{\alpha}_{\text{E}} \approx 0.827 \text{ mm}^{-1}$, at 200 keV and 300 keV, respectively. Using Eq. 13, we then estimated the initial charge density, $\rho$, for each energy, yielding $\approx 1.12 \times 10^{-11}$ C $mm^{-3}$ ($\approx 6.99 \times 10^7$ $e^-$ $mm^{-3}$) and $\approx 1.19 \times 10^{-11}$ C $mm^{-3}$ ($\approx 7.43 \times 10^7$ $e^-$ $mm^{-3}$), respectively (see Table 1). A residual increase of ≈ 7 % in both $\bar{\alpha}_{\text{E}}$ and $\rho$ values was observed when the energy was increased by 50 %.

It should be emphasized that determining $\bar{\alpha}_{\mathrm{E}}$ is essential for estimating electron-cloud growth due to repulsion over any drift distance, $z$ (see Eq. 12). We have also estimated the corresponding repulsion expansion coefficient $\bar{\beta}_{\mathrm{E}}$ (see Eq. 14) from ($\bar{\beta}_{\mathrm{E}} = \bar{\alpha}_{\mathrm{E}} v_d$) to give $\bar{\beta}_{\mathrm{E}} \approx 1.22 \times 10^{-2}$ $ns^{-1}$ and $\bar{\beta}_{\mathrm{E}} \approx 1.30 \times 10^{-2}$ $ns^{-1}$, at 200 keV and 300 keV, respectively (see Table 1). Knowing $\bar{\beta}_{\mathrm{E}}$ at any energy, we can estimate the effective transverse electron-cloud widths in CdTe-Timepix3 detectors at any drift time (less than 200 ns [7,8,10]) via Eqs. 9–11, provided the energy-dependent electron-cloud initial semi-axes are known, as in this work.

Table 1. Photoelectron cloud physical parameters measured with two irradiation configurations (V-vertical and H-horizontal), for 200 keV and 300 keV gamma-ray beams. $W_{\mathrm{R}}$ and $W_{\mathrm{D}}$ are the weights of the repulsion and diffusion contributions, respectively. The colored cells indicate values with higher percent standard deviations and are farther from the others. The 2.0 mm-thick CdTe-Timepix3 detector was operated at a bias voltage of –300 V ($E_z \approx 1.5$ kV/cm), an energy threshold of 4.0 keV, and a temperature of ≈ 28 ºC.

| Energy (keV) | Conf. | Axis | $W_R$(%) | $W_D$(%) | Transverse initial size (μm) | $\alpha$ ($mm^{-1}$) | $\bar{\alpha}_{\mathrm{Conf.}}$ ($mm^{-1}$) | Longitudinal initial size(μm) | $\bar{\alpha}_{\mathrm{E}}$ ($mm^{-1}$)<br>$\bar{\beta}_{\mathrm{E}}$ ($10^{-2} ns^{-1}$) | $\rho$<br>($10^{-11}$ $Cmm^{-3}$)<br>($10^7 e^- mm^{-3}$) |
|---|---|---|---|---|---|---|---|---|---|---|
| 200 | V | *X* | 51.1±9.5 | 49.9±4.1 | $A_0 \approx 45.8 \pm 2.7$ | 1.30±0.26 | 0.837±0.051 | $C_0 \approx 59.2 \pm 5.1$ | 0.777±0.027<br>1.22±0.04 | 1.12±0.04<br>6.99±0.02 |
| | | *Y* | 46.7±3.1 | 53.3±1.5 | $B_0 \approx 52.8 \pm 0.6$ | 0.819±0.052 | | | | |
| | H | *X* | 46.0±3.1 | 54.0±1.5 | $A_0 \approx 54.7 \pm 0.5$ | 0.741±0.047 | 0.754±0.031 | $C_0 \approx 52.9 \pm 2.3$ | | |
| | | *Y* | 46.9±2.7 | 53.1±1.3 | $B_0 \approx 54.8 \pm 0.4$ | 0.764±0.042 | | | | |
| 300 | V | *X* | 54.9±3.4 | 45.1±1.4 | $A_0 \approx 61.4 \pm 0.4$ | 0.843±0.047 | 0.824±0.033 | $C_0 \approx 56.7 \pm 2.5$ | 0.827±0.025<br>1.30±0.04 | 1.19±0.04<br>7.43±0.02 |
| | | *Y* | 54.6±3.9 | 45.4±1.5 | $B_0 \approx 62.6 \pm 0.6$ | 0.801±0.052 | | | | |
| | H | *X* | 52.9±4.2 | 47.1±1.7 | $A_0 \approx 62.3 \pm 0.6$ | 0.752±0.054 | 0.830±0.035 | $C_0 \approx 56.2 \pm 2.5$ | | |
| | | *Y* | 56.5±3.3 | 43.5±1.3 | $B_0 \approx 61.7 \pm 0.5$ | 0.889±0.047 | | | | |

In general, the initial semi-axes ($A_0$, $B_0$, $C_0$) increase from the 200 keV to 300 keV gamma-ray beam (see Table 1), so the initial charge density increases by ≈ 10% (again, except for the vertical configuration at 200 keV), which is in agreement with the results obtained directly from Eq. 13 (see Table 1).

Finally, using the numerical electron-cloud parameters inferred by the model (Eqs. 16–17) and presented in Table 1 (assuming the measured effective transverse widths are dominated by intrinsic charge-cloud formation and transport, with residual detector-response effects), we overlay the results estimated directly from Eq. 12 of the general model onto the experimental data shown in Fig. 9 for comparison, thereby providing general model consistency. The agreement is very good, except for the 200-keV *X*-axis data in the vertical configuration (see Fig. 10).

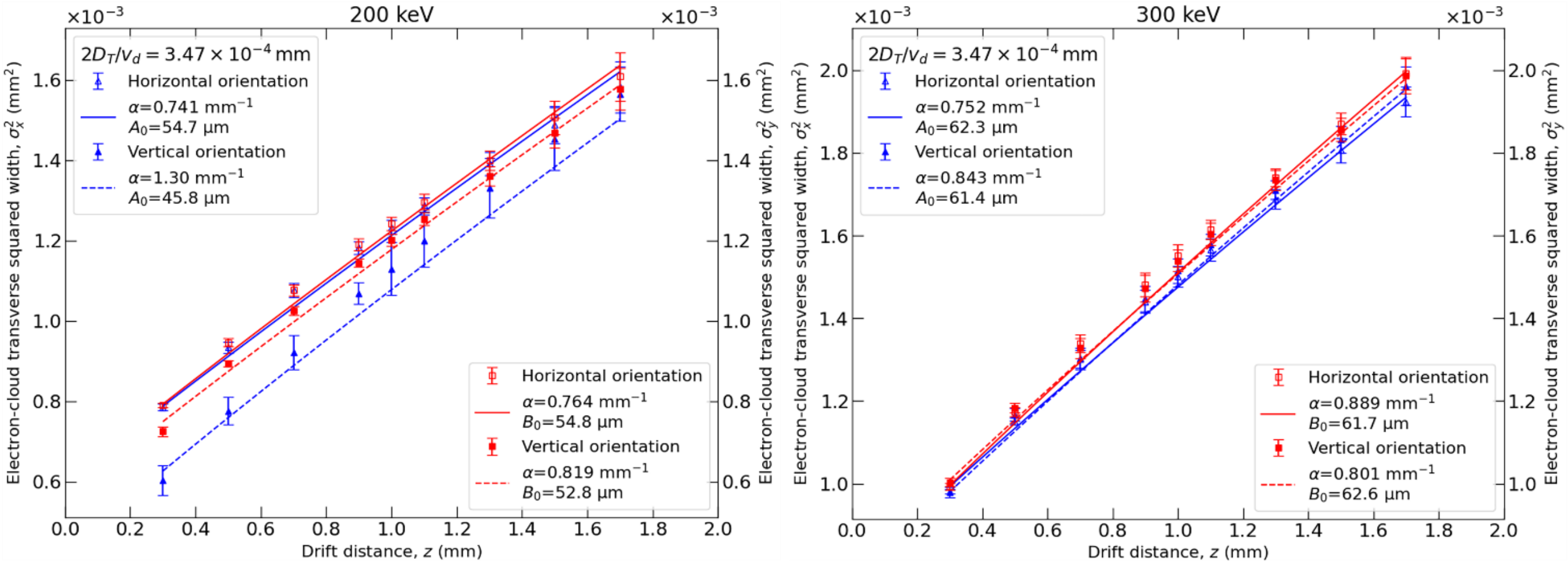

Fig. 10. Effective transverse electron-cloud squared widths versus drift distance, as in Fig. 9, including curves with results estimated directly from Eq. 12 of the general model using the charge-cloud parameters presented in Table 1.

## 4. Summary and conclusions

In this work, we present depth-resolved measurements of single-cluster electron-cloud evolution in a 2.0 mm-thick CdTe-Timepix3 detector using micro-sized, nearly 100% linearly polarized, monochromatic synchrotron gamma-ray beams at 200 and 300 keV. Centroid-aligned charge projections and integrated Gaussian fits yield the effective transverse widths along the detector's *X*- and *Y*-axes. In summary, we provide:

- direct measurements of effective transverse electron-cloud widths, $\sigma_x$ and $\sigma_y$, versus drift distance, $z$;
- an estimate of the maximum effective electron-cloud radius, $r_{max}$, in the *XY* readout plane at $z = 2.00$ mm;
- a uniformly charged ellipsoid model for the electron-cloud of the photoelectron track;
- a general analytical model, including all the intrinsic contributions to electron-cloud broadening: initial electron-cloud extension, thermal diffusion, and Coulomb repulsion;
- an independent estimate of the electron thermal diffusion contribution, via the Einstein relation, using the electron mobility derived from independent drift-velocity measurements;
- the initial semi-axes of the ellipsoidal electron-cloud ($A_0$, $B_0$, $C_0$) along the detector's *X*-, *Y*-, and *Z*-axes;
- the weights of the repulsion and diffusion contributions to the squared-width first-order growth coefficients along the *X*- and *Y*-axes;
- the extraction of the Coulomb-expansion parameters, $\alpha$ and $\beta$, which characterize the repulsion-driven expansion per unit drift distance and per unit drift time, respectively;
- a validation of the electron-cloud evolution general analytical model up to drift times of approximately 110 ns.

It should be noted that we independently calculated the diffusion contribution directly from the electron transverse diffusion coefficient, $D_T \approx 27.2 \pm 0.2 \text{ cm}^2\text{s}^{-1}$, derived from the electron mobility, $\mu_e \approx (1.05 \pm 0.01) \times 10^3$ $\text{cm}^2\text{V}^{-1}\text{s}^{-1}$), obtained in turn from the experimental electron drift velocity, $v_d \approx (1.57 \pm 0.01) \times 10^6$ cm/s.

Applying the analytical model to the experimental data showed that the two initial transverse semi-axes are similar ($A_0 \approx B_0$), whereas the initial longitudinal semi-axis is smaller ($C_0 < A_0 \approx B_0$). Accordingly, we expect the repulsion terms in Eqs. 16 and 17 to be similar, whereas the repulsion term in Eq. 18, which was not measured in this work, must be lower. The inferred initial semi-axes ($A_0$, $B_0$, $C_0$) are approximately (55, 55, 53) μm and (62, 62, 56) μm, at 200 and 300 keV, respectively. We also observed that the weights of the repulsion, $W_R$, and diffusion, $W_D$, contributions to the first-order growth coefficients, along the *X*- and *Y*-axes, are about 47% and 53%, and about 55% and 45%, at 200 and 300 keV, respectively, indicating an increase of about 20% in the weight of the repulsion contribution with energy. Finally, the estimated Coulomb-expansion coefficients are $\approx 0.777 \pm 0.027 \text{ mm}^{-1}$ [$\approx (1.22 \pm 0.04) \times 10^{-2} \text{ ns}^{-1}$] and $\approx 0.827 \pm 0.025 \text{ mm}^{-1}$ [$\approx (1.30 \pm 0.04) \times 10^{-2} \text{ ns}^{-1}$], respectively, with a residual increase of ≈ 7 % when the energy increased by 50 %.

An interesting observation from this work is that the energy dependence of the Coulomb-expansion parameters appears weak (since the initial charge density of the energetic electron track must depend weakly on, or even be independent of, energy), which, combined with the diffusion parameters' independence from energy, allows the general model introduced here to be extended to other energies of interest in sub-MeV gamma-ray astrophysics, namely the 50–500 keV range.

In conclusion, these results are particularly important given the pressing need for validated experimental data on effective electron-cloud dimensions as a function of interaction depth under realistic conditions. Such data can inform further event-selection methodologies and simulations using tools such as MEGAlib [13] for Compton imaging [5] and polarimetry [6] in the 0.1–1 MeV gamma-ray band, particularly within the THOR-SR Compton telescope framework.

Additionally, the proposed reconstruction methodology still requires simulation-based calibration to determine whether the measured effective transverse widths are dominated by intrinsic charge-cloud formation and transport, with detector-response effects as a secondary contribution. We intend to implement our detection system in a dedicated detector simulation tool such as CadTool [28] or Allpix$^2$ [29,30]. We aim to simulate charge transport, diffusion, electric fields, weighting potentials, and electronic readout digitization. Comparing the charge-cloud widths reconstructed from simulated pixel signals with the charge-cloud widths before digitization, at each interaction depth, would quantify any systematic bias in the experimental methodology presented here. In particular, it would assess how induced signals from the pixels' 3D weighting fields and the pixel threshold—whose effect grows as the cloud spreads—alter the measured width.

Finally, to further fine-tune the coincidence time window for better event selection, it would be valuable to estimate the effective longitudinal width of the electron cloud collected at the pixelated anode (*i.e.*, the effective width of the charge-cloud projection along the *Z*-axis, $\sigma_z$) as a function of depth. The methodology should analyze the ToA, $t_{k,i}$, of each hit pixel $i$ in cluster $k$ in the selected single-cluster events, after applying the time-delay corrections. For each selected cluster, $t_{k,i}$ should be measured relative to the minimum ToA of the first pixel activated in the cluster, $t_{k,i_min}$ (the reference time for each cluster $k$, associated with the electron cloud's leading edge at the pixelated anode). This yields $t'_{k,i} = \Delta t_{k,i}$ and the corresponding relative depth, $z'_{k,i}$, values:

$$t'_{k,i} = \Delta t_{k,i} = t_{k,i} - t_{k,i_min} \qquad \therefore \qquad z'_{k,i} = v_d \Delta t_{k,i} = v_d (t_{k,i} - t_{k,i_min}) \tag{20}$$

Then, the clusters' time distributions (*i.e.*, relative ToA distributions) should be reconstructed, and integrated Gaussian fits should be used to extract the effective longitudinal width of the electron cloud at each depth. However, pixel ToA values represent only the average depths of different longitudinal segments within individual electron clouds. In addition, the CdTe-Timepix3 detector's time resolution, up to 1.56 ns [31–33], limits sensitivity to small depth differences. Therefore, accurate measurements are feasible only for higher-energy electrons.

## CRediT authorship contribution statement

**D. S. Rodrigues**: Investigation, Conceptualization, Methodology, Software, Formal Analysis, Visualization, Validation, Data Curation, Writing - Review & Editing.

**J. M. Maia**: Investigation, Funding Acquisition, Supervision, Conceptualization, Resources, Methodology, Formal Analysis, Visualization, Validation, Writing - Original Draft, Writing - Review & Editing.

**A. M. F. Trindade**: Investigation, Conceptualization, Resources, Methodology, Formal Analysis, Validation, Writing - Review & Editing.

**R. M. Curado da Silva**: Investigation, Funding Acquisition, Resources, Project Administration, Writing - Review & Editing.

**P. G. H. Carmo**: Investigation, Methodology, Software, Data Curation, Writing - Review & Editing.

**M. Letra**: Investigation, Methodology, Software, Data Curation, Writing - Review & Editing.

**J. F. Sousa**: Investigation, Methodology, Software, Data Curation, Writing - Review & Editing.

## Declaration of competing interest

The authors declare that they have no known competing financial interests or personal relationships that could have appeared to influence the work reported in this paper.

## Data Availability Statement

The datasets analysed in the current study are available from the corresponding author on reasonable request.

## Code Availability Statement

The code generated for the current study is available from the corresponding author on reasonable request.

## Acknowledgments

This work was supported by the European Space Agency, through the PRODEX Experiment Arrangement No 4000141332, and by the Portuguese Space Agency, Lisbon, Portugal, in the framework of the project THOR-SR (TGF and High-energy astrophysics Observatory for gamma-Rays on board the Space Rider). We acknowledge the European Synchrotron Radiation Facility (ESRF) for providing synchrotron radiation facilities under proposal MI-1482 (THOR on board Space Rider prototype gamma-ray spectroscopic and polarimetric performance). We thank Gavin Vaughan for assistance and support in using beamline ID15A, 16–21 July 2024. The THOR-SR collaboration acknowledges ADVACAM s.r.o., Praha, Czech Republic, for providing the QUAD model with 4 CdTe-Timepix3 detectors.

## References

[1] Rafael Ballabriga, et al., Nucl. Instrum. Methods Phys. Res. Sect. A Acceler. Spectrom. Detect. Assoc. Equip. **878**, 10 (2018). https://doi.org/10.1016/j.nima.2017.07.029

[2] X. Llopart, et al., Nucl. Instrum. Methods Phys. Res. Sect. A Acceler. Spectrom. Detect. Assoc. Equip. **581**, 485 (2017). https://doi.org/10.1016/j.nima.2007.08.079

[3] T. Poikela, et al., J. Instrum. **9**, C05013 (2014). https://dx.doi.org/10.1088/1748-0221/9/05/C05013

[4] B. Bergmann, et al., Eur. Phys. J. C **79**, 165 (2019). https://doi.org/10.1140/epjc/s10052-019-6673-z

[5] D. Turecek, et al., J. Instrum. **15**, C01014 (2020). https://doi.org/10.1088/1748-0221/15/01/C01014

[6] J.F. Sousa et al., Astroparticle Physics **175**, 103181 (2026). https://doi.org/10.1016/j.astropartphys.2025.103181

[7] M. Benoit, L.A. Hamel, Nucl. Instrum. Methods Phys. Res. Sect. A Acceler. Spectrom. Detect. Assoc. Equip. **606**, 508 (2009). https://doi.org/10.1016/j.nima.2009.04.019.

[8] S.E. Boggs, Nucl. Instrum. Methods Phys. Res. Sect. A Acceler. Spectrom. Detect. Assoc. Equip. **1052**, 168310 (2023). https://doi.org/10.1016/j.nima.2023.168310

[9] J. Šolc et al., Physica Medica **101**, 79 (2022). https://doi.org/10.1016/j.ejmp.2022.08.002

[10] M. Ballester et al., Sensors **24**, 7123 (2024). https://doi.org/10.3390/s24227123

[11] X. Xie et al., Nucl. Instrum. Methods Phys. Res. Sect. A Acceler. Spectrom. Detect. Assoc. Equip. **1081**, 170894 (2026). https://doi.org/10.1016/j.nima.2025.170894

[12] P. Smolyanskiy et al., Phys. Scr. **99**, 015301 (2024). https://doi.org/10.1088/1402-4896/ad10dd

[13] A. Zoglauer, et al., New Astronomy Reviews **50**(7-8), 629 (2006). https://doi.org/10.1016/j.newar.2006.06.049

[14] ADVACAM s.r.o., U Pergamenky 12, 170 00 Praha 7, Czech Republic. http://advacam.com/. Accessed 15 September 2026

[15]ESRF−European Synchrotron Radiation Facility, Grenoble, France. https://www.esrf.fr/UsersAndScience/Experiments/ID15A. Accessed 25 August 2026

[16] Carmo, P., Curado Da Silva, R. M., Letra, M., Maia Pereira, J. M., Sousa, J., & Trindade, A. [Dataset] (2027). European Synchrotron Radiation Facility. https://doi.org/10.15151/ESRF-ES-1729370923

[17] M. J. Berger et al., NIST Standard Reference Database **124** (2017). https://dx.doi.org/10.18434/T4NC7P

[18] X-ray data booklet, LBNL/PUB-490 Rev.3. https://xdb.lbl.gov/. Accessed 15 September 2026

[19] M. J. Berger et al., NIST Standard Reference Database **8** (XGAM) (2010). https://dx.doi.org/10.18434/T48G6X

[20] M. Khalil et al., J. Instrum. **14**, C01018 (2019). https://doi.org/10.1088/1748-0221/14/01/C01018

[21] B. Bergmann, et al., Eur. Phys. J. C **77**, 421 (2017). https://doi.org/10.1140/epjc/s10052-017-4993-4

[22] J. Wen et al., Nucl. Instrum. Methods Phys. Res. Sect. A Acceler. Spectrom. Detect. Assoc. Equip. **1021**, 165954 (2022). https://doi.org/10.1016/j.nima.2021.165954

[23] M. Khalil et al., J. Synchrotron Rad. **25**, 1650 (2018). https://doi.org/10.1107/S1600577518013838

[24] G. F. Knoll, Radiation Detection and Measurement, 4th ed. (Wiley, Hoboken, NJ, USA, 2010).

[25] K. Kanaya and S. Okayama, J. Phys. D: Appl. Phys. **5**, 43 (1972). https://doi.org/10.1088/0022-3727/5/1/308

[26] T. Chattopadhyay, J. Astrophys. Astron. **42**, 106 (2021). https://doi.org/10.1007/s12036-021-09769-5

[27] Alan Owens, A. Peacock, Nucl. Instrum. Methods Phys. Res. Sect. A Acceler. Spectrom. Detect. Assoc. Equip. **531** (1-2), 18 (2004). https://doi.org/10.1016/j.nima.2004.05.071

[28] H. Allaire et al., Condens. Matter **11**, 43 (2026). https://doi.org/10.3390/condmat11040043

[29] P. Christodoulou et al., J. Instrum. **19**, C01026 (2024). https://doi.org/10.1088/1748-0221/19/01/C01026

[30] S. Spannagel et al., Nucl. Instrum. Methods Phys. Res. Sect. A Acceler. Spectrom. Detect. Assoc. Equip. **901**,164 (2018). https://doi.org/10.1016/j.nima.2018.06.020

[31] Y. Auad et al., Ultramicroscopy **257**, 113889 (2024). https://doi.org/10.1016/j.ultramic.2023.113889

[32] F. Pitters et al., J. Instrum. **14**, P05022 (2019). https://doi.org/10.1088/1748-0221/14/05/P05022

[33] R. Geertsema, Dialing back time on Timepix3: A study on the timing performance of Timepix3, arXiv:2201.09275v1. https://doi.org/10.48550/arXiv.2201.09275. Accessed 18 October 2026